\documentclass[superscriptaddress, 12pt, aps, prl,  preprint, longbibliography]{revtex4-2}
\usepackage{graphicx}
\usepackage{epstopdf}
\usepackage{color}
\usepackage{amsmath, amssymb}
\usepackage{xr-hyper}
\usepackage[colorlinks, linkcolor=red, citecolor=blue,backref=page]{hyperref}

\begin{document}
\raggedbottom
\title{The Hydrogen-Bonded Stretching Band of Interfacial Water Arises from Depth-Dependent Buildup and Partial Cancellation Instead of a Single-Layer Fingerprint}
\author{Jiajia HUANG}
\affiliation{Department of Physics, The Hong Kong University of Science and Technology, Clear Water Bay, Hong Kong, P. R. China.}
\author{Rui Hou}
\affiliation{Department of Physics, The Hong Kong University of Science and Technology, Clear Water Bay, Hong Kong, P. R. China.}

\author{Ding Pan}
\affiliation{Department of Physics, The Hong Kong University of Science and Technology, Clear Water Bay, Hong Kong, P. R. China.}
\affiliation{Department of Chemistry, The Hong Kong University of Science and Technology, Clear Water Bay, Hong Kong, P. R. China}

\begin{abstract}
    Vibrational sum-frequency generation (SFG) spectroscopy is widely used to probe interfacial water, but the depth origin of the hydrogen-bonded stretching band remains difficult to establish because intermolecular coupling and vibrational delocalization make the response nonlocal. Here we calculate the electric-dipole SFG response of a D$_2$O slab using a machine-learning potential together with molecular dipole and polarizability models trained on first-principles data. The machine-learning approach extends the simulation to 16,384 molecules and allows us to move the sampling boundary into the slab. We show that the outer interfacial regions build the negative hydrogen-bonded O–D stretching response, whereas the deepest sampled interval adds a response of opposite sign at low frequency. The cumulative line shape is therefore controlled by depth-dependent buildup and partial cancellation rather than by a single interfacial layer. Intermolecular cross-correlations contribute substantially to the negative band, while the positive high-frequency feature is mainly intramolecular. These results provide a depth-resolved interpretation of the SFG response complementary to phase-resolved SFG/DFG experiments.

\end{abstract}

\maketitle

\section{Introduction}
Sum frequency generation (SFG) spectroscopy has emerged as a powerful tool for probing the molecular-level structure and dynamics of water-air interfaces, which play a crucial role in a wide range of chemical, physical, and atmospheric processes. SFG spectroscopy is a nonlinear optical technique that selectively probes the interfacial region by combining two input laser beams of different frequencies to generate a signal at the sum frequency of the two beams. The resulting SFG spectrum provides information on the vibrational modes of interfacial molecules, which can be used to infer their orientation, ordering, and hydrogen bonding \cite{Du1993Vibrational,Shen2006SumFrequency}.


Conventional SFG measurements report an effective susceptibility integrated along the surface normal and therefore do not directly retain the depth dependence of the molecular response \cite{Fellows2024Depth}. 
Phase-resolved and polarization-dependent SFG/DFG measurements can constrain the spatial extent of the anisotropic response and distinguish it from a bulk-like quadrupolar contribution, but the molecular origin of the signal at successive depths still relies on simulation \cite{Yu2022Polarizationa,Fellows2024How,Fellows2024Depth}. 
Recent work on the comparatively localized H--O--H bending vibration has revealed that molecular orientation varies systematically with depth across the interfacial region \cite{Fellows2026Twisting}, while the vibrational responses remain largely unperturbed. 
The hydrogen-bonded stretching band provides a complementary problem because strong intermolecular coupling and vibrational delocalization can make its response nonlocal across molecular layers. Layer-resolved first-principles simulations of the air--water interface have recently assigned the response to the topmost one or two layers, with an SFG-active thickness of about 9.5 \AA\ \cite{Wang2026SpectralSimilarity}. Whether that layer decomposition survives a sign-resolved, system-size-converged analysis of the hydrogen-bonded stretching band has not been established.
Simulations that resolve the spectrum by depth are consequently important for distinguishing the contributions of different interfacial water layers \cite{Liang2019Ab,Chiang2023Bulklike}.

Another particular controversy has surrounded a broad, small peak around 3200 cm$^{-1}$ occasionally observed in SFG spectra. In early simulations, Morita et al.\cite{ishiyamaVibrationalSpectroscopicResponse2009a, ishiyamaAnalysisAnisotropicLocal2009, ishiyamaMolecularDynamicsSimulations2012}  
and Skinner et al.\cite{pieniazekSurfaceLiquidWater2011, pieniazekInterpretationWaterSurface2011} reproduced the positive band, proposing it results from coupling between dangling and H-bonded O-H groups.  
However, Tahara\cite{adhikariAccurateDeterminationComplex2015a} and Yamaguchi\cite{yamaguchiDevelopmentSinglechannelHeterodynedetected2015} pointed out artifacts in the phase measurements, demonstrating the 3200 cm$^{-1}$ peak is absent in SFG spectra of the intrinsic water-air interface.  
This has been corroborated through multiple improved measurements and simulations using accurate force fields, including POLI2VS and ab initio MD simulations\cite{ohtoInitioMolecularDynamics2015}. 
Though present in some early studies, the 3200 cm$^{-1}$ peak likely stemmed from issues including insufficient sampling, poor molecular models, and improper O-H group definitions in simulations\cite{ohtoInitioMolecularDynamics2015, ohtoAccessingAccuracyDensity2019, khatibSumFrequencyGeneration2017a}.

To overcome these challenges, a variety of theoretical techniques have been developed to complement SFG spectroscopy and provide a more complete understanding of interfacial structure. Ab initio molecular dynamics is a prevailing method to accurately probe the vibrational properties and electronic structures, including IR\cite{zhang2010first, zhang2011first} and Raman spectroscopy\cite{quantumcal2013wan}, which can be used to probe the vibrational modes of interfacial molecules in the bulk and near-surface regions. This can complement the SFG spectrum and provide additional information on the hydrogen bonding and ordering of water molecules.

Nonetheless, a positive 3200 cm$^{-1}$ peak has been measured at specific perturbed interfaces, including isotopically diluted water\cite{nihonyanagiUnifiedMolecularView2011}, electrolyte solutions\cite{verreaultConventionalPhaseSensitiveVibrational2012}, and hydrophobic interfaces\cite{gragsonInvestigationsStructureHydrogen1998}. This suggests the feature may arise from perturbations to the hydrogen-bond network\cite{raymondHydrogenBondingInteractionsVapor2003}. Further simulations provided evidence that vibrational coupling and energy transfer could induce a low-frequency positive contribution at such interfaces\cite{pieniazekInterpretationWaterSurface2011}. The limited system sizes used in most previous first-principles simulations also make it difficult to construct a bulk-like interior and to resolve small, depth-dependent contributions from successive water layers.

These considerations motivate a depth-dependent analysis of the broad hydrogen-bonded stretching response in a large scale simulation. Rather than attributing weak spectral features to a single local hydrogen-bonding structure, we examine how contributions with different signs build up across successive interfacial layers.

In this paper, we model the electric-dipole SFG response with first-principles-trained machine-learning models and focus on how the calculated spectrum builds up with depth. Compared with the surface-specific velocity--velocity correlation approach, the dipole--polarizability time correlation directly includes molecular dipoles, polarizabilities, and their intermolecular cross correlations, but its computational cost is high \cite{MoritaHynes2002,Liang2019Ab}. Recent large-scale implementations have also highlighted the need to assess convergence with respect to both trajectory parameters and spectral processing \cite{Musil2026LargeScale}. We therefore construct three machine-learning models for the force field, molecular dipole moments, and molecular polarizabilities. Their combination enables us to calculate the stretching-region SFG response for a large water slab, reaching 16,384 water molecules, and to resolve the contributions of successive interfacial layers.

\section{Results}
\begin{figure}[htpb]
    \centering
    \includegraphics[width=1.0\textwidth]{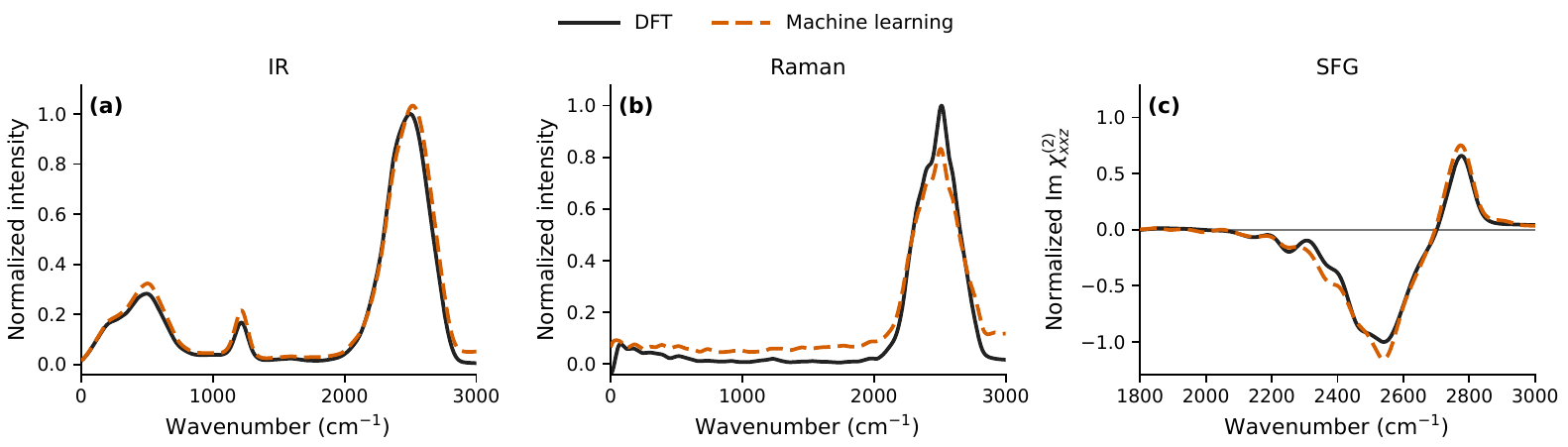}
    \caption{Validation of the neural-network dipole and polarizability models for a D$_2$O slab. (a) Infrared, (b) isotropic Raman, and (c) imaginary SFG spectra calculated using DFT and neural-network molecular responses evaluated along the same ab initio molecular dynamics trajectory. }
    \label{fig:ir-raman-sfg}
\end{figure}

We trained three neural-network models for the force field, molecular dipole moments, and molecular polarizabilities using DFT data (see Methods in the Supplementary Information). We first validated the dipole and polarizability models by comparing the IR, Raman, and SFG spectra of the water slab, as shown in Fig. \ref{fig:ir-raman-sfg}. The predicted spectra reproduce the main line shapes of the corresponding DFT spectra, supporting the use of the models for the depth-dependent analysis. Because the simulations contain heavy water, frequencies discussed below refer to the O--D stretching region unless otherwise noted.

The IR spectrum of the water slab shows a broad O--D stretching band peaked at 2400 cm$^{-1}$ and a bending band near 1200 cm$^{-1}$.
The peak at $\sim$500~cm$^{-1}$ originates from a librational mode, while the peak at $\sim$200~cm$^{-1}$ arises from intermolecular charge fluctuations \cite{Sharma2005Intermolecular}.

In the Raman spectrum, the O--D stretching band is the dominant feature, similar to bulk heavy water.
Several weak features appear below 500 cm$^{-1}$. Such low-frequency structure is sensitive to collective intermolecular motions and to cancellation between correlation terms; we therefore do not assign these weak features here.

In the SFG spectrum, a pronounced negative band centered around $\sim$2400--2600 cm$^{-1}$ is associated with hydrogen-bonded O--D groups whose net orientation points toward the bulk phase, whereas the positive feature at higher frequency ($\sim$2700--2900 cm$^{-1}$) arises from more weakly hydrogen-bonded or dangling O--D groups oriented toward the air side. The opposite signs reflect opposite net orientations of these interfacial species. Compared with the bulk-sensitive IR and Raman spectra, the SFG response is strongly suppressed at low frequency because contributions from locally centrosymmetric environments cancel. The agreement between the DFT and neural-network results supports the use of the learned molecular responses for the following depth-dependent analysis.

 
\begin{figure}[htpb]
    \centering
    \includegraphics[width=0.8\textwidth]{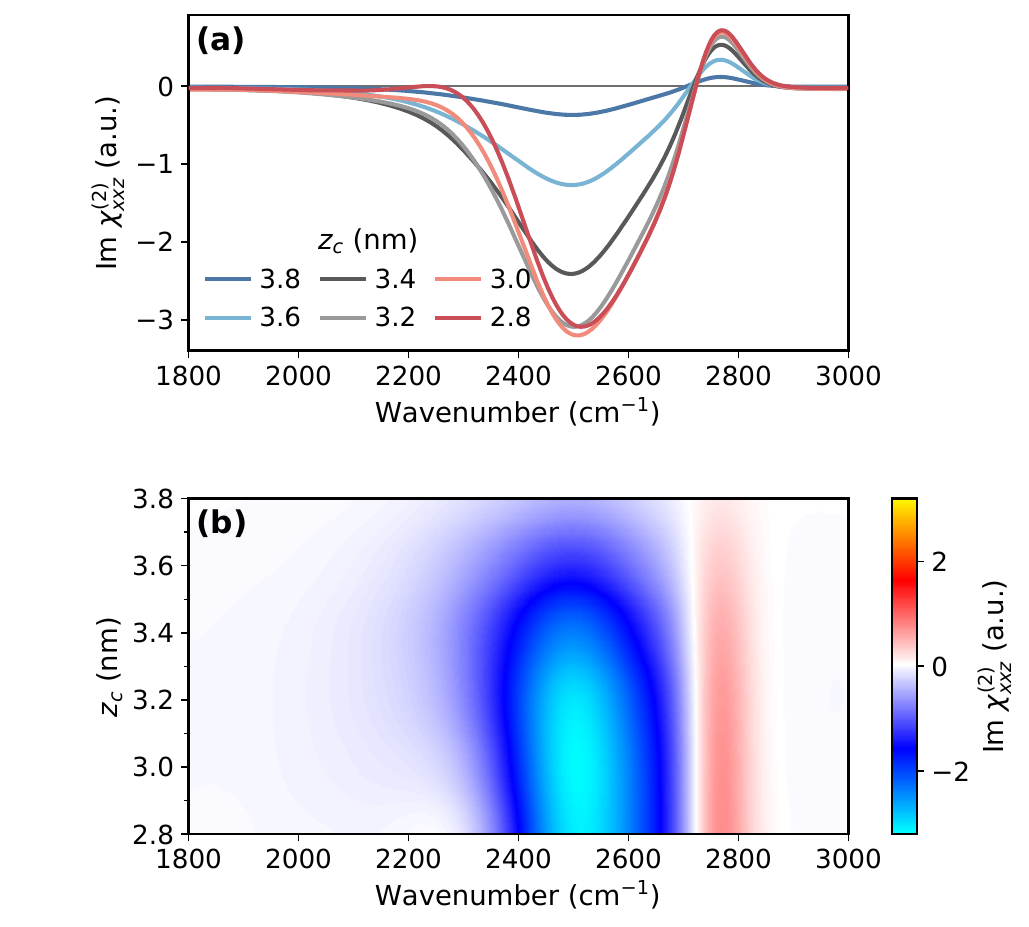}
    \caption{Cumulative SFG response. (a) Imaginary electric-dipole susceptibility, $\operatorname{Im}\chi_{xxz}^{(2)}$, for six cumulative selections with inner boundaries $z_c=3.8$–$2.8$ nm. Each selection includes molecules satisfying $|z|\geq z_c$. (b) 2D  representation of the same cumulative spectra, displayed using a normalized Gaussian-weighted average along $z_c$ with a standard deviation of 0.10 nm. The vertical coordinate denotes the selection boundary rather than a local molecular depth, and the color scale represents the cumulative response.
    }
    \label{fig:sfg-zc}
    \end{figure}

Figure~\ref{fig:sfg-zc} demonstrates that the hydrogen-bonded stretching response builds up across multiple interfacial layers rather than originating from a single surface monolayer.
Relative to the Gibbs dividing surface located at $z_{\text{GDS}}=3.86$~nm (Fig.~S3 in the Supplementary Information), moving the inner sampling boundary $z_c$ from 3.8 to 2.8~nm extends the probed region roughly 1.1~nm into the liquid.
The outermost selection at $z_c=3.8$ nm gives only a weak response. 
The high-frequency free-O--D feature at $\sim$2767~cm$^{-1}$ is established close to the surface and nearly saturates once $z_c$ passes 3.2~nm, confirming that dangling O--D bonds are confined to the immediate vapor boundary. 
By contrast, the broad negative band grows substantially as the boundary moves inward, reaching its maximum negative amplitude near 2500~cm$^{-1}$ at $z_c=3.0$~nm while exhibiting only a modest blueshift.
Notably, the response on the low-frequency edge of this band first becomes more negative with depth and then reverses, crossing zero near $\sim$2250 cm$^{-1}$ and turning weakly positive at $z_c=2.8$ nm.
The depth-frequency map in Fig. \ref{fig:sfg-zc}(b) shows this buildup directly: the negative hydrogen-bonded band is present across the whole selection range and deepens as $z_c$ decreases, while the free-O--D feature keeps a nearly fixed frequency and grows more slowly. These cumulative line shape therefore reflects a depth-dependent accumulation of response rather than a single interfacial layer.

\begin{figure}[htpb]
    \centering
    \includegraphics[width=0.8\textwidth]{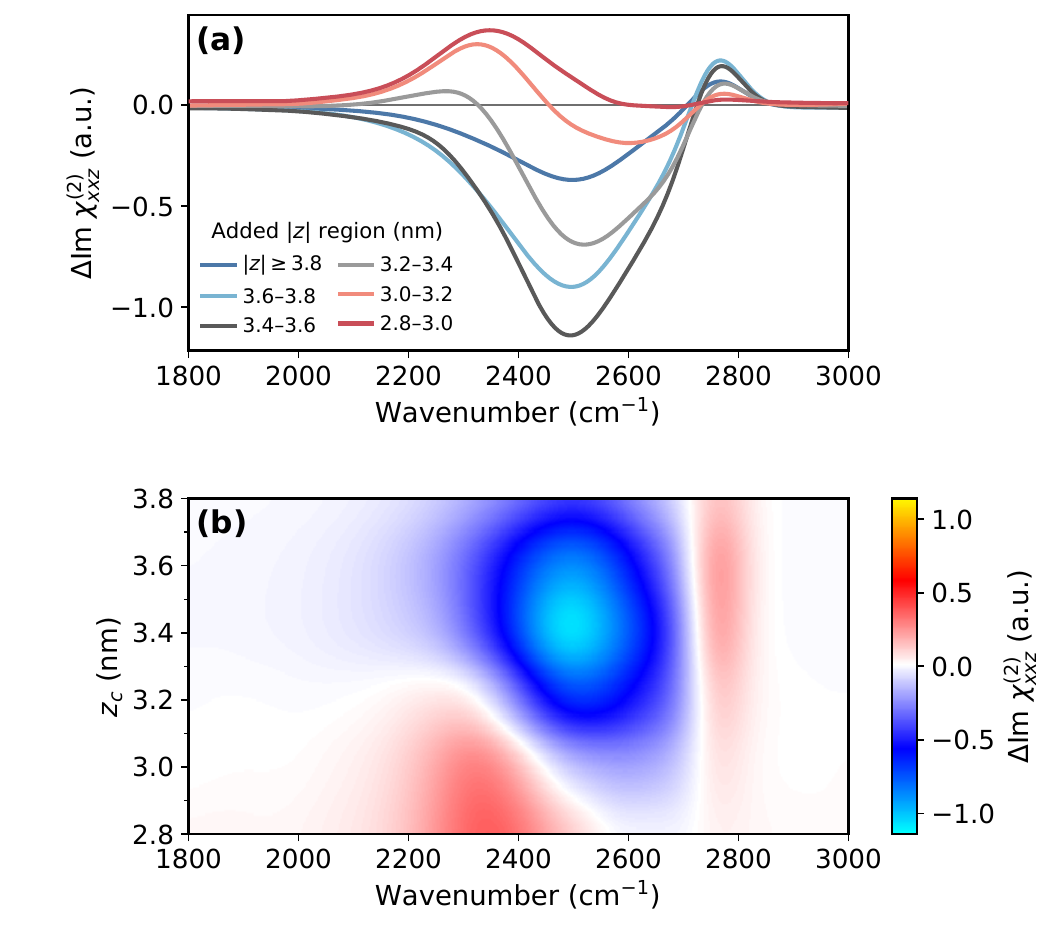}
    \caption{Incremental SFG response . (a) The response of the outermost selection, $|z|\geq3.8$ nm, and the differences between successive cumulative spectra, $\Delta\operatorname{Im}\chi_{xxz}^{(2)}$, for the five water layers indicated in the legend. The six spectra sum to the cumulative response at $z_c=2.8$ nm. (b) 2D representation of these increments, obtained by normalized Gaussian-weighted averaging with a standard deviation of 0.10 nm.  }
    \label{fig:sfg-increments}
\end{figure}

To isolate the contribution of each successive depth interval, Fig.~\ref{fig:sfg-increments} decomposes the cumulative buildup into discrete increments, $\Delta\operatorname{Im}\chi_{xxz}^{(2)}$, defined as the difference between neighboring cumulative spectra.  
Each increment captures both the response within the newly added water slice and its cross-correlations with the outer region. 
The free-O--D peak near 2767~cm$^{-1}$ appears predominantly in the outermost intervals (3.4--3.8~nm), consistent with its rapid saturation in Fig.~\ref{fig:sfg-zc}(a).
Meanwhile, the negative hydrogen-bonded band is carried mainly by the outer and subsurface layers. As the water layer moves deeper, the negative peak first shifts slightly to lower wavenumber (from 2498 to 2494 cm\(^{-1}\)), and both this red shift and the negative amplitude reach their maximum in the 3.4--3.6 nm layer. 
With further depth, the negative contribution weakens and its residual feature shifts strongly to higher wavenumber (2494 \(\to\) 2601 cm\(^{-1}\)), and finally the negative feature disappears in the deepest layer. 
Notably, the deep layers ($z_c < 3.4$) also develop a positive contribution around $\approx$ 2300 cm$^{-1}$, opposite in sign to the response of the outer layers.
Panel (b) shows the same decomposition as a depth--frequency map: a broad negative region centered near 2500 cm$^{-1}$ at $z_c\approx3.5$ nm, a weaker positive region at low frequency centered near $z_c\approx2.9$ nm, and a narrow positive stripe near 2767 cm$^{-1}$. Partial cancellation among these layer-resolved features determines the cumulative line shape.

    \begin{figure}[htpb]
    \centering
    \includegraphics[width=1.0\textwidth]{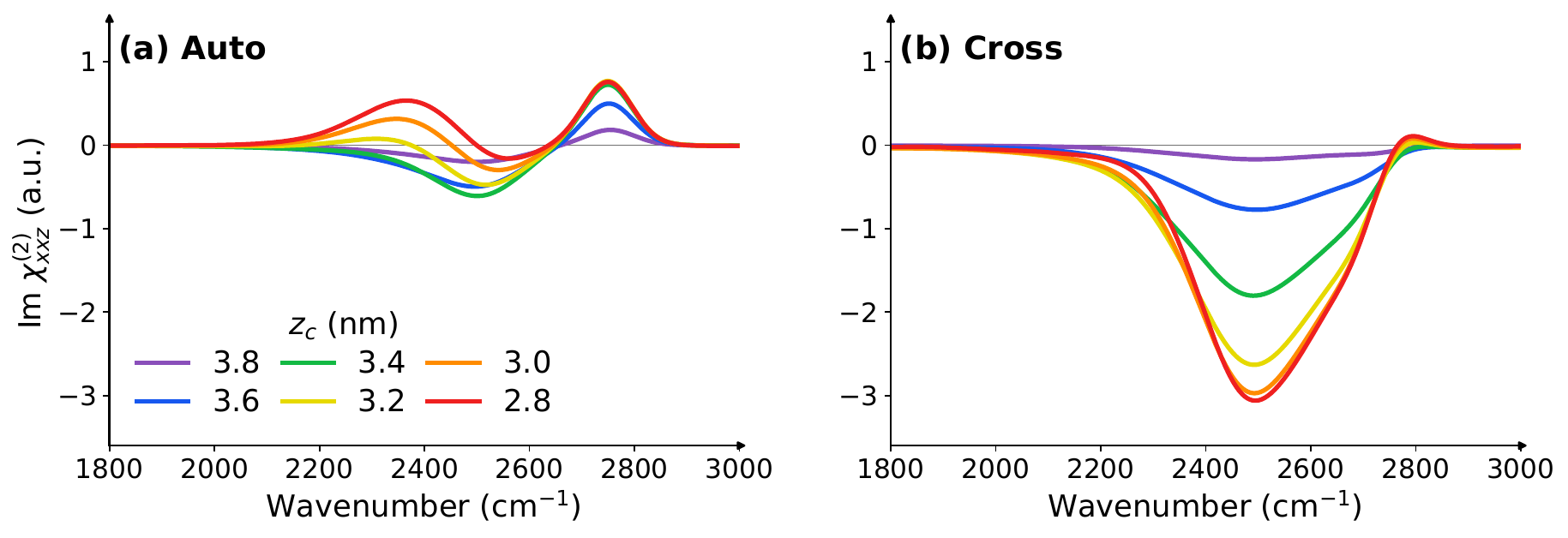}
    \caption{Correlation decomposition of the cumulative SFG response. (a) Intramolecular autocorrelation and (b) intermolecular cross-correlation contributions to $\operatorname{Im}\chi_{xxz}^{(2)}$ for inner boundaries $z_c=3.8$–$2.8$ nm.  At each boundary, the sum of the two contributions gives the total cumulative response.
    }
    \label{fig:sfg-components}
    \end{figure}


To determine which correlations produce this depth evolution, Fig.~\ref{fig:sfg-components} decomposes the cumulative response into intramolecular autocorrelation and intermolecular cross-correlation terms (see Fig.~S4 in the Supplementary Information for the corresponding incremental decomposition). The strong negative hydrogen-bonded band is overwhelmingly dominated by intermolecular cross-correlations, whereas the high-frequency free-O--D peak arises almost exclusively from intramolecular autocorrelations. Physically, in the outer and subsurface regions, strongly hydrogen-bonded O--D groups orient preferentially toward the bulk, and vibrational coupling along with induced-dipole interactions between neighboring molecules cooperatively amplifies this negative response. Farther inside the slab ($z \simeq 2.8\text{--}3.2$~nm), however, as the local hydrogen-bond network approaches bulk-like tetrahedral coordination, a subtle reorientation of strongly hydrogen-bonded molecules yields a positive intramolecular autocorrelation contribution around $\approx 2300$~cm$^{-1}$ that partially compensates the negative intermolecular cross-correlation tail. This decomposition demonstrates that the negative outer-region band is fundamentally collective and nonlocal in origin, while deeper intramolecular terms govern the low-frequency cancellation.





Figure~S5 of the Supplementary Information compares the deepest sampled cumulative response with published phase-resolved spectra of the neat D$_2$O--air interface from three experimental groups \cite{Chiang2023Bulklike,Xu2019IsotopicSFG,Fellows2024How}. Each full-band response is normalized to the magnitude of its negative hydrogen-bonded-band minimum over 2300--2650 cm$^{-1}$. Large discrepancies appear among the different measurements, particularly in the low-frequency region, where a weak positive feature near 2300 cm$^{-1}$ has been the subject of ongoing debate \cite{Xu2019IsotopicSFG,Ahmed2020Comment,Xu2020Response,Sun2016PhaseReference,Chiang2023Bulklike,Fellows2024How}. While earlier phase-sensitive measurements with $z$-cut quartz referencing reported a weak positive low-frequency band in D$_2$O \cite{Xu2019IsotopicSFG,Xu2020Response}, subsequent studies demonstrated that this apparent feature depends sensitively on phase calibration \cite{Ahmed2020Comment,Sun2016PhaseReference}, Fresnel-factor corrections \cite{Chiang2023Bulklike}, and the separation of bulk-like nonresonant backgrounds \cite{Fellows2024How}. Specifically, recent Fresnel-corrected and purely resonant spectra show no robust positive peak around 2300 cm$^{-1}$ \cite{Chiang2023Bulklike,Fellows2024How}, confirming that it is not an intrinsic single-layer fingerprint of the neat D$_2$O--air interface.

Our depth-resolved decomposition offers a microscopic rationale for why the low-frequency edge of the stretching band is so delicate. Because the negative intermolecular response from the outer layers and the positive intramolecular contribution from the deeper subsurface region ($z \simeq 2.8\text{--}3.2$~nm) largely cancel one another near 2250--2350 cm$^{-1}$, the resulting net electric-dipole susceptibility is inherently small and sensitive to integration boundaries and optical field corrections. Note that in Fig.~S5, the published optical-correction and field-response conventions are retained, so the comparison focuses on overall spectral line shapes rather than quantitatively equivalent susceptibilities. 
Relative to the Fresnel- and local-field-corrected spectrum of Chiang et al.\cite{Chiang2023Bulklike}, our simulation captures the overall broad line shape of the hydrogen-bonded band, while showing a slight blueshift and lower relative amplitude for the free-O--D peak. These remaining quantitative discrepancies reflect a well-known balance between the neglect of nuclear quantum effects\cite{Litman2023Fully,Medders2016}---which redshift O--D stretching frequencies by $\sim 80\text{--}90\text{ cm}^{-1}$\cite{Litman2023Fully}---and the intrinsic tendency of the SCAN functional to overstructure hydrogen-bonded water (causing a compensating redshift in the H-bonded region)\cite{ohtoAccessingAccuracyDensity2019,chen2017,xu2019} while slightly stiffening covalent dangling O--D bonds, together with higher-order electric-quadrupole and magnetic-dipole contributions\cite{Shen2011Quadrupole,Lehmann2026Multipolar}.


Taken together, our findings reshape the microscopic interpretation of interfacial vibrational spectra in three critical ways. First, they demonstrate that the effective probing depth of SFG is governed by vibrational delocalization rather than a universal geometric thickness. While localized modes—such as the free O--D stretch ($\sim$2767~cm$^{-1}$) and the H--O--H bend \cite{Fellows2026Twisting}—act as true surface-monolayer probes, strong intermolecular coupling extends the active depth of the hydrogen-bonded stretching band beyond 1~nm. Second, the near-complete cancellation between outer intermolecular cross-correlations and deeper subsurface intramolecular autocorrelations near 2250--2350~cm$^{-1}$ offers a general mechanism for spectral variations across different aqueous interfaces. In neat water, these opposing terms balance to yield a vanishingly small net signal; however, in isotopically diluted water \cite{nihonyanagiUnifiedMolecularView2011} (where intermolecular coupling is decoupled), electrolyte solutions \cite{verreaultConventionalPhaseSensitiveVibrational2012} (where interfacial fields reorient subsurface dipoles), or hydrophobic interfaces \cite{gragsonInvestigationsStructureHydrogen1998}, disrupting this delicate cancellation naturally unmasks a positive low-frequency feature. Finally, from a methodological standpoint, capturing this subtle depth-dependent compensation requires both first-principles accuracy in the electronic response and system sizes large enough to accommodate a genuine bulk-like interior, highlighting the necessity of large-scale machine-learning approaches for modeling complex liquid interfaces.

\section{Conclusion}

In summary, by integrating first-principles-trained machine-learning models for the potential energy surface, molecular dipole moments, and polarizabilities, we have established the depth-resolved microscopic origin of the electric-dipole SFG response for a large D$_2$O slab comprising 16,384 molecules. Our findings demonstrate that the broad hydrogen-bonded O--D stretching band is not a localized fingerprint of the topmost molecular monolayer; rather, its cumulative line shape emerges from depth-dependent buildup and partial cancellation across an extended interfacial region spanning more than 1~nm.

Correlation decomposition uncovers a fundamental mechanistic distinction across spectral regions and depths. Whereas the high-frequency free-O--D peak ($\sim$2767~cm$^{-1}$) is intramolecular in origin and converges rapidly at the immediate vapor boundary, the broad negative hydrogen-bonded band builds up across outer and subsurface layers via collective intermolecular cross-correlations. Crucially, deeper subsurface water layers ($z \simeq 2.8\text{--}3.2$~nm) introduce a positive intramolecular autocorrelation contribution near $\approx 2300$~cm$^{-1}$ that partially cancels the negative intermolecular tail at the low-frequency edge.

Beyond resolving the neat water--air interface, this work provides a general physical framework for interpreting vibrational sum-frequency spectra across diverse aqueous interfaces. By demonstrating that the effective probing depth of SFG is governed by vibrational delocalization—and that weak low-frequency features reflect a fragile balance between opposing depth-dependent correlations rather than distinct "ice-like" surface species—our results caution against purely local, reductionist spectral assignments. Ultimately, this study underscores the necessity of system-size-converged, nonlocal theoretical frameworks to bridge the gap between interfacial structure and nonlinear vibrational spectroscopy in complex chemical, biological, and atmospheric systems.

\clearpage
\begin{center}
    \includegraphics[width=0.8\textwidth]{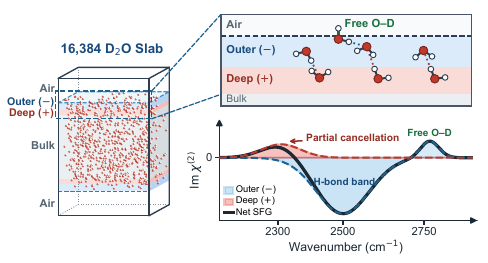}\\[6pt]
    \textbf{Table of Contents Graphic}
\end{center}

\bibliography{ref}

@article{chen2017,
  author  = {Chen, Mohan and Ko, Hsin-Yu and Remsing, Richard C. and Calegari Andrade, Marcos F. and Santra, Biswajit and Sun, Zhaoru and Selloni, Annabella and Car, Roberto and Klein, Michael L. and Perdew, John P. and Wu, Xifan},
  title   = {Ab initio theory and modeling of water},
  journal = {Proc. Natl. Acad. Sci. U.S.A.},
  year    = {2017},
  volume  = {114},
  number  = {41},
  pages   = {10846--10851},
  doi     = {10.1073/pnas.1712499114}
}

@article{xu2019,
  author  = {Xu, Jianhang and Chen, Mohan and Zhang, Cui and Wu, Xifan},
  title   = {First-principles study of the infrared spectrum in liquid water from a systematically improved description of {H}-bond network},
  journal = {Phys. Rev. B},
  year    = {2019},
  volume  = {99},
  number  = {20},
  pages   = {205123},
  doi     = {10.1103/PhysRevB.99.205123}
}

@article{Medders2016,
  author  = {Medders, Gregory R. and Paesani, Francesco},
  title   = {Dissecting the Molecular Structure of the Air/Water Interface from Quantum Simulations of the Sum-Frequency Generation Spectrum},
  journal = {J. Am. Chem. Soc.},
  year    = {2016},
  volume  = {138},
  number  = {11},
  pages   = {3912--3919},
  doi     = {10.1021/jacs.6b00893}
}

@article{Shen2011Quadrupole,
  author  = {Ji, Na and Ostroverkhov, Victor and Tian, Chuanshan and Shen, Y. Ron},
  title   = {Characterization of Vibrational Resonances of Water-Vapor Interfaces by Phase-Sensitive Sum-Frequency Spectroscopy},
  journal = {Phys. Rev. Lett.},
  year    = {2008},
  volume  = {100},
  number  = {9},
  pages   = {096102},
  doi     = {10.1103/PhysRevLett.100.096102}
}

@article{Litman2023Fully,
  author  = {Litman, Yair and Lan, Jinggang and Nagata, Yuki and Wilkins, David M.},
  title   = {Fully First-Principles Surface Spectroscopy with Machine Learning},
  journal = {J. Phys. Chem. Lett.},
  year    = {2023},
  volume  = {14},
  number  = {36},
  pages   = {8175--8182},
  doi     = {10.1021/acs.jpclett.3c01989}
}

@Article{Ahmed2020Comment,
  author  = {Ahmed, Mohammed and Nojima, Yuki and Nihonyanagi, Satoshi and Yamaguchi, Shoichi and Tahara, Tahei},
  title   = {Comment on ``{Phase-sensitive sum frequency vibrational spectroscopic study of air/water interfaces: H2O, D2O, and diluted isotopic mixtures}''},
  journal = {J. Chem. Phys.},
  year    = {2020},
  volume  = {152},
  pages   = {237101},
  doi     = {10.1063/1.5126062}
}

@Article{Xu2020Response,
  author  = {Xu, Xiaofan and Shen, Y. Ron and Tian, Chuanshan},
  title   = {Response to ``Comment on Phase-sensitive sum frequency vibrational spectroscopic study of air/water interfaces: H2O, D2O, and diluted isotopic mixtures''},
  journal = {J. Chem. Phys.},
  year    = {2020},
  volume  = {152},
  pages   = {237102},
  doi     = {10.1063/5.0003734}
}

@Article{Sun2016PhaseReference,
  author  = {Sun, Shumei and Liang, Rongda and Xu, Xiaofan and Zhu, Heyuan and Shen, Y. Ron and Tian, Chuanshan},
  title   = {Phase reference in phase-sensitive sum-frequency vibrational spectroscopy},
  journal = {J. Chem. Phys.},
  year    = {2016},
  volume  = {144},
  pages   = {244711},
  doi     = {10.1063/1.4954824}
}

@Article{Chiang2023Bulklike,
  author    = {Chiang, Kuo-Yang and Yu, Xiaoqing and Yu, Chun-Chieh and Seki, Takakazu and Sun, Shumei and Bonn, Mischa and Nagata, Yuki},
  journal   = {Phys. Rev. Lett.},
  title     = {Bulklike {{Vibrational Coupling}} of {{Surface Water Revealed}} by {{Sum-Frequency Generation Spectroscopy}}},
  year      = {2023},
  issn      = {0031-9007},
  number    = {25},
  pages     = {256202},
  volume    = {131},
  doi       = {10.1103/physrevlett.131.256202},
  fjournal  = {Physical Review Letters},
  publisher = {American Physical Society},
  urldate   = {2024-06-06},
}

@article{zhang2010first,
  title={First-principle analysis of the IR stretching band of liquid water},
  author={Zhang, Cui and Donadio, Davide and Galli, Giulia},
  journal={J. Phys. Chem. Lett.},
  volume={1},
  number={9},
  pages={1398--1402},
  year={2010},
  doi={10.1021/jz100232z},
  publisher={ACS Publications}
}

@article{zhang2011first,
  title={First principles simulations of the infrared spectrum of liquid water using hybrid density functionals},
  author={Zhang, Cui and Donadio, Davide and Gygi, Fran{\c{c}}ois and Galli, Giulia},
  journal={J. Chem. Theory Comp.},
  volume={7},
  number={5},
  pages={1443--1449},
  year={2011},
  doi={10.1021/ct2000952},
  publisher={ACS Publications}
}

@article{quantumcal2013wan,
  title={Raman spectra of liquid water from ab initio molecular dynamics: vibrational signatures of charge fluctuations in the hydrogen bond network},
  author={Wan, Quan and Spanu, Leonardo and Galli, Giulia A and Gygi, Fran{\c{c}}ois},
  journal={J. Chem. Theory Comput.},
  volume={9},
  number={9},
  pages={4124--4130},
  year={2013},
  doi={10.1021/ct4005307},
  publisher={ACS Publications}
}

@Article{ishiyamaVibrationalSpectroscopicResponse2009a,
  author  = {Ishiyama, Tatsuya and Morita, Akihiro},
  journal = {J. Phys. Chem. C},
  title   = {Vibrational Spectroscopic Response of Intermolecular Orientational Correlation at the Water Surface},
  year    = {2009},
  issn    = {1932-7447, 1932-7455},
  number  = {37},
  pages   = {16299--16302},
  volume  = {113},
  doi     = {10.1021/jp9060957},
  langid  = {english},
  urldate = {2023-03-30},
}

@Article{ishiyamaAnalysisAnisotropicLocal2009,
  author  = {Ishiyama, Tatsuya and Morita, Akihiro},
  journal = {J. Chem. Phys.},
  title   = {Analysis of Anisotropic Local Field in Sum Frequency Generation Spectroscopy with the Charge Response Kernel Water Model},
  year    = {2009},
  issn    = {0021-9606, 1089-7690},
  number  = {24},
  pages   = {244714},
  volume  = {131},
  doi     = {10.1063/1.3279126},
  langid  = {english},
  urldate = {2023-03-30},
}

@Article{ishiyamaMolecularDynamicsSimulations2012,
  author     = {Ishiyama, Tatsuya and Takahashi, Hideaki and Morita, Akihiro},
  journal    = {Phys. Rev. B},
  title      = {Molecular Dynamics Simulations of Surface-Specific Bonding of the Hydrogen Network of Water: A Solution to the Low Sum-Frequency Spectra},
  year       = {2012},
  issn       = {1098-0121, 1550-235X},
  number     = {3},
  pages      = {035408},
  volume     = {86},
  doi        = {10.1103/PhysRevB.86.035408},
  langid     = {english},
  shorttitle = {Molecular Dynamics Simulations of Surface-Specific Bonding of the Hydrogen Network of Water},
  urldate    = {2023-03-30},
}

@Article{pieniazekSurfaceLiquidWater2011,
  author     = {Pieniazek, Piotr A. and Tainter, Craig J. and Skinner, James L.},
  journal    = {J. Am. Chem. Soc.},
  title      = {Surface of Liquid Water: Three-Body Interactions and Vibrational Sum-Frequency Spectroscopy},
  year       = {2011},
  issn       = {0002-7863},
  number     = {27},
  pages      = {10360--10363},
  volume     = {133},
  doi        = {10.1021/ja2026695},
  publisher  = {American Chemical Society},
  shorttitle = {Surface of Liquid Water},
  urldate    = {2023-03-04},
}

@Article{pieniazekInterpretationWaterSurface2011,
  author   = {Pieniazek, P. A. and Tainter, C. J. and Skinner, J. L.},
  journal  = {J. Chem. Phys.},
  title    = {Interpretation of the Water Surface Vibrational Sum-Frequency Spectrum},
  year     = {2011},
  issn     = {0021-9606, 1089-7690},
  number   = {4},
  pages    = {044701},
  volume   = {135},
  doi      = {10.1063/1.3613623},
  fjournal = {The Journal of Chemical Physics},
  langid   = {english},
  urldate  = {2022-10-27},
}

@Article{adhikariAccurateDeterminationComplex2015a,
  author   = {Adhikari, Aniruddha},
  journal  = {J. Chem. Phys.},
  title    = {Accurate Determination of Complex {\emph{{$\chi$}}} {\textsuperscript{(2)}} Spectrum of the Air/Water Interface},
  year     = {2015},
  issn     = {0021-9606, 1089-7690},
  number   = {12},
  pages    = {124707},
  volume   = {143},
  doi      = {10.1063/1.4931485},
  fjournal = {The Journal of Chemical Physics},
  langid   = {english},
  urldate  = {2022-10-27},
}

@Article{yamaguchiDevelopmentSinglechannelHeterodynedetected2015,
  author   = {Yamaguchi, Shoichi},
  journal  = {J. Chem. Phys.},
  title    = {Development of Single-Channel Heterodyne-Detected Sum Frequency Generation Spectroscopy and Its Application to the Water/Vapor Interface},
  year     = {2015},
  issn     = {0021-9606, 1089-7690},
  number   = {3},
  pages    = {034202},
  volume   = {143},
  doi      = {10.1063/1.4927067},
  fjournal = {The Journal of Chemical Physics},
  langid   = {english},
  urldate  = {2023-03-30},
}

@Article{ohtoInitioMolecularDynamics2015,
  author   = {Ohto, Tatsuhiko and Usui, Kota and Hasegawa, Taisuke and Bonn, Mischa and Nagata, Yuki},
  journal  = {J. Chem. Phys.},
  title    = {Toward {\emph{Ab Initio}} Molecular Dynamics Modeling for Sum-Frequency Generation Spectra; an Efficient Algorithm Based on Surface-Specific Velocity-Velocity Correlation Function},
  year     = {2015},
  issn     = {0021-9606, 1089-7690},
  number   = {12},
  pages    = {124702},
  volume   = {143},
  doi      = {10.1063/1.4931106},
  fjournal = {The Journal of Chemical Physics},
  langid   = {english},
  urldate  = {2020-12-11},
}

@Article{ohtoAccessingAccuracyDensity2019,
  author  = {Ohto, Tatsuhiko and Dodia, Mayank and Xu, Jianhang and Imoto, Sho and Tang, Fujie and Zysk, Frederik and K{\"u}hne, Thomas D. and Shigeta, Yasuteru and Bonn, Mischa and Wu, Xifan and Nagata, Yuki},
  journal = {J. Phys. Chem. Lett.},
  title   = {Accessing the Accuracy of Density Functional Theory through Structure and Dynamics of the Water\textendash Air Interface},
  year    = {2019},
  issn    = {1948-7185, 1948-7185},
  number  = {17},
  pages   = {4914--4919},
  volume  = {10},
  doi     = {10.1021/acs.jpclett.9b01983},
  langid  = {english},
  urldate = {2021-01-04},
}

@Article{khatibSumFrequencyGeneration2017a,
  author    = {Khatib, R{\'e}mi and Sulpizi, Marialore},
  journal   = {J. Phys. Chem. Lett.},
  title     = {Sum Frequency Generation Spectra from Velocity\textendash Velocity Correlation Functions},
  year      = {2017},
  number    = {6},
  pages     = {1310--1314},
  volume    = {8},
  doi       = {10.1021/acs.jpclett.7b00207},
  publisher = {American Chemical Society},
  urldate   = {2021-01-04},
}

@Article{nihonyanagiUnifiedMolecularView2011,
  author  = {Nihonyanagi, Satoshi and Ishiyama, Tatsuya and Lee, Touk-kwan and Yamaguchi, Shoichi and Bonn, Mischa and Morita, Akihiro and Tahara, Tahei},
  journal = {J. Am. Chem. Soc.},
  title   = {Unified Molecular View of the Air/Water Interface Based on Experimental and Theoretical {$\chi$} {\textsuperscript{(2)}} Spectra of an Isotopically Diluted Water Surface},
  year    = {2011},
  issn    = {0002-7863, 1520-5126},
  number  = {42},
  pages   = {16875--16880},
  volume  = {133},
  doi     = {10.1021/ja2053754},
  langid  = {english},
  urldate = {2021-06-17},
}

@Article{verreaultConventionalPhaseSensitiveVibrational2012,
  author     = {Verreault, Dominique and Hua, Wei and Allen, Heather C.},
  journal    = {J. Phys. Chem. Lett.},
  title      = {From Conventional to Phase-Sensitive Vibrational Sum Frequency Generation Spectroscopy: Probing Water Organization at Aqueous Interfaces},
  year       = {2012},
  number     = {20},
  pages      = {3012--3028},
  volume     = {3},
  doi        = {10.1021/jz301179g},
  publisher  = {American Chemical Society},
  shorttitle = {From Conventional to Phase-Sensitive Vibrational Sum Frequency Generation Spectroscopy},
  urldate    = {2023-10-10},
}

@Article{gragsonInvestigationsStructureHydrogen1998,
  author    = {Gragson, D. E. and Richmond, G. L.},
  journal   = {J. Phys. Chem. B},
  title     = {Investigations of the Structure and Hydrogen Bonding of Water Molecules at Liquid Surfaces by Vibrational Sum Frequency Spectroscopy},
  year      = {1998},
  issn      = {1520-6106},
  number    = {20},
  pages     = {3847--3861},
  volume    = {102},
  doi       = {10.1021/jp9806011},
  publisher = {American Chemical Society},
  urldate   = {2023-10-10},
}

@Article{raymondHydrogenBondingInteractionsVapor2003,
  author  = {Raymond, Elizabeth A. and Tarbuck, Teresa L. and Brown, Mac G. and Richmond, Geraldine L.},
  journal = {J. Phys. Chem. B},
  title   = {Hydrogen-Bonding Interactions at the Vapor/Water Interface Investigated by Vibrational Sum-Frequency Spectroscopy of HOD/H {\textsubscript{2}} O/D {\textsubscript{2}} O Mixtures and Molecular Dynamics Simulations},
  year    = {2003},
  issn    = {1520-6106, 1520-5207},
  number  = {2},
  pages   = {546--556},
  volume  = {107},
  doi     = {10.1021/jp021366w},
  langid  = {english},
  urldate = {2021-06-10},
}

@Article{Liang2019Ab,
  author    = {Liang, Chungwen and Jeon, Jonggu and Cho, Minhaeng},
  journal   = {J. Phys. Chem. Lett.},
  title     = {{\emph{Ab Initio}} Modeling of the Vibrational Sum-Frequency Generation Spectrum of Interfacial Water},
  year      = {2019},
  issn      = {1948-7185},
  number    = {5},
  pages     = {1153--1158},
  volume    = {10},
  doi       = {10.1021/acs.jpclett.9b00291},
  langid    = {english},
  publisher = {American Chemical Society (ACS)},
  urldate   = {2021-03-04},
}

@Article{Fellows2024How,
  author     = {Fellows, Alexander P. and Duque, Álvaro Díaz and Balos, Vasileios and Lehmann, Louis and Netz, Roland R. and Wolf, Martin and Thämer, Martin},
  journal    = {Langmuir},
  title      = {How {Thick} is the {Air}--{Water} {Interface}?---{A} {Direct} {Experimental} {Measurement} of the {Decay} {Length} of the {Interfacial} {Structural} {Anisotropy}},
  year       = {2024},
  issn       = {0743-7463},
  number     = {35},
  pages      = {18760--18772},
  volume     = {40},
  doi        = {10.1021/acs.langmuir.4c02571},
  publisher  = {American Chemical Society},
  shorttitle = {How {Thick} is the {Air}–{Water} {Interface}?},
  urldate    = {2026-05-02T.869Z},
}

@Article{Yu2022Polarizationa,
  author    = {Yu, Chun-Chieh and Seki, Takakazu and Chiang, Kuo-Yang and Tang, Fujie and Sun, Shumei and Bonn, Mischa and Nagata, Yuki},
  journal   = {The Journal of Physical Chemistry B},
  title     = {Polarization-{Dependent} {Heterodyne}-{Detected} {Sum}-{Frequency} {Generation} {Spectroscopy} as a {Tool} to {Explore} {Surface} {Molecular} {Orientation} and Ångström-{Scale} {Depth} {Profiling}},
  year      = {2022},
  issn      = {1520-6106},
  number    = {33},
  pages     = {6113--6124},
  volume    = {126},
  doi       = {10.1021/acs.jpcb.2c02178},
  publisher = {American Chemical Society},
  urldate   = {2026-05-02T.432Z},
}

@Article{Sharma2005Intermolecular,
  author     = {Sharma, Manu and Resta, Raffaele and Car, Roberto},
  journal    = {Phys. Rev. Lett.},
  title      = {Intermolecular {Dynamical} {Charge} {Fluctuations} in {Water}: {A} {Signature} of the {H}-{Bond} {Network}},
  year       = {2005},
  number     = {18},
  pages      = {187401},
  volume     = {95},
  doi        = {10.1103/PhysRevLett.95.187401},
  fjournal   = {Physical Review Letters},
  publisher  = {American Physical Society},
  shorttitle = {Intermolecular {Dynamical} {Charge} {Fluctuations} in {Water}},
  urldate    = {2024-07-24},
}

@Article{Fellows2026Twisting,
  author  = {Fellows, Alexander P. and Lehmann, Louis and D{\'i}az Duque, {\'A}lvaro and Wolf, Martin and Netz, Roland R. and Th{\"a}mer, Martin},
  journal = {Sci. Adv.},
  title   = {The importance of layer-dependent molecular twisting for the structural anisotropy of interfacial water},
  year    = {2026},
  number  = {17},
  pages   = {eadz5505},
  volume  = {12},
  doi     = {10.1126/sciadv.adz5505},
}

@Article{Lehmann2026Multipolar,
  author  = {Lehmann, Louis and Becker, Maximilian R. and Tepper, Lucas and Fellows, Alexander P. and D{\'i}az Duque, {\'A}lvaro and Th{\"a}mer, Martin and Wolf, Martin and Netz, Roland R.},
  journal = {Nat. Commun.},
  title   = {Multipolar electric and magnetic contributions to sum-frequency generation spectra reveal biaxial interfacial water structure},
  year    = {2026},
  pages   = {4333},
  volume  = {17},
  doi     = {10.1038/s41467-026-72345-4},
}

@Article{Du1993Vibrational,
  author  = {Du, Q. and Superfine, R. and Freysz, E. and Shen, Y. R.},
  journal = {Phys. Rev. Lett.},
  title   = {Vibrational Spectroscopy of Water at the Vapor/Water Interface},
  year    = {1993},
  number  = {15},
  pages   = {2313--2316},
  volume  = {70},
  doi     = {10.1103/PhysRevLett.70.2313},
}

@Article{Shen2006SumFrequency,
  author  = {Shen, Y. R. and Ostroverkhov, Victor},
  journal = {Chem. Rev.},
  title   = {Sum-Frequency Vibrational Spectroscopy on Water Interfaces: Polar Orientation of Water Molecules at Interfaces},
  year    = {2006},
  number  = {4},
  pages   = {1140--1154},
  volume  = {106},
  doi     = {10.1021/cr040377d},
}

@Article{Fellows2024Depth,
  author  = {Fellows, Alexander P. and D{\'i}az Duque, {\'A}lvaro and Balos, Vasileios and Lehmann, Louis and Netz, Roland R. and Wolf, Martin and Th{\"a}mer, Martin},
  journal = {J. Phys. Chem. C},
  title   = {Sum-Frequency Generation Spectroscopy of Aqueous Interfaces: The Role of Depth and Its Impact on Spectral Interpretation},
  year    = {2024},
  number  = {49},
  pages   = {20733--20750},
  volume  = {128},
  doi     = {10.1021/acs.jpcc.4c06650},
}

@Article{MoritaHynes2002,
  author  = {Morita, Akihiro and Hynes, James T.},
  journal = {J. Phys. Chem. B},
  title   = {A Theoretical Analysis of the Sum Frequency Generation Spectrum of the Water Surface. II. Time-Dependent Approach},
  year    = {2002},
  number  = {3},
  pages   = {673--685},
  volume  = {106},
  doi     = {10.1021/jp0133438},
}

@Article{Musil2026LargeScale,
  author  = {Musil, Patrik and Kroutil, Ond{\v{r}}ej and Pezzotti, Simone and Gaigeot, Marie-Pierre and P{\v{r}}edota, Milan},
  journal = {J. Chem. Theory Comput.},
  title   = {Large-Scale Calculation of Vibrational Sum Frequency Generation Spectra of Aqueous Interfaces},
  year    = {2026},
  number  = {6},
  pages   = {3044--3060},
  volume  = {22},
  doi     = {10.1021/acs.jctc.5c02160},
}

@Article{Wang2026SpectralSimilarity,
  author  = {Wang, Yong and Li, Yifan and Du, Linhan and Zhang, Chunyi and Agosta, Lorenzo and Calegari Andrade, Marcos and Selloni, Annabella and Car, Roberto},
  journal = {Phys. Rev. Lett.},
  title   = {Spectral Similarity Masks Structural Diversity at Hydrophobic Water Interfaces},
  year    = {2026},
  pages   = {056202},
  volume  = {136},
  doi     = {10.1103/PhysRevLett.136.056202},
}

@article{Xu2019IsotopicSFG,
  author = {Xu, Xiaofan and Shen, Y. Ron and Tian, Chuanshan},
  title = {Phase-sensitive sum frequency vibrational spectroscopic study of air/water interfaces: {H2O}, {D2O}, and diluted isotopic mixtures},
  journal = {The Journal of Chemical Physics},
  year = {2019},
  volume = {150},
  pages = {144701},
  doi = {10.1063/1.5081135}
}
\end{document}